# Identification of Critical Slippage Effects on Laser-Plasma-Accelerator Driven Free-Electron Lasers

A.H. Lumpkin[†,1] and H. P. Freund[2]
[1]Fellow of the American Physical Society, Naperville, IL, USA
[2]University of Maryland, College Park, MD, USA

Laser-plasma-accelerators are now being used in free-electron lasers. However, the ultra-short electron bunches may lead to rapid slippage of the light ahead of the electrons thereby limiting amplification. We consider a recent experiment where the short bunch length did indeed limit amplification. Simulations reproduce the slippage and the data. However, modulated electrons which have been left behind bunch ballistically as they propagate further. This acts as an optical klystron where the first section of the undulator acts as the modulator and the remainder of the undulator is the radiator.

Free-electron lasers (FELs) have been successfully operated in the x-ray regime driven by multi-GeV rf linear accelerators in the United States [1], Germany [2], and Japan [3] to name just three for the last two decades. However, they are large facilities that cost in the $1B range. With the improvement of laser-plasma-accelerator (LPA) beam quality and reliability, the application to LPA-driven free-electron lasers (LPAFELs) has become a research interest for the international community [4-7]. The goal for a more compact light source facility due to the high gradients achievable in the LPA is a reasonable long-range goal to achieve a compact x-ray source, but the effort starts with the visible and extreme ultraviolet (EUV) regimes.

However, such ultra-short LPA electron beams in the visible and EUV self-amplified spontaneous emission (SASE) FEL regimes is challenging due to the rapid slippage of the light ahead of the electrons. In these cases, the rapid slippage is important in two LPAFEL experiments at 27 nm [4] and 420 nm [5]. When electron bunch length is comparable to the slippage over some segment of the undulator then the SASE FEL exponential gain is limited. This has been observed even in an rf-linac-driven FEL where the slippage over a long undulator/FODO lattice was comparable to the bunch length and limited the saturation efficiency [8,9]. However, the ultra-short bunches found in LPAFELs place these devices in a new FEL operational regime.

In this Letter, we describe a detailed analysis of slippage in a recent LPAFEL experiment [5] using the MINERVA [10,11] simulation code which utilizes the slowly varying envelope approximation (SVEA) to average the wave equation over the fast time scale but it does not employ the wiggler-averaged orbit approximation for the electron trajectories. As a result, small integration steps are required through the undulator to resolve the wiggle motion. In so doing, slippage can be implemented by interpolation on each integration step or after an arbitrary number of steps. In particular, as will be discussed below, it was found that application of slippage at intervals shorter than once per undulator period is necessary to capture the interaction dynamics for this LPAFEL.

Slippage in this LPAFEL is so rapid that the optical field slips ahead of the electron bunch and saturation is not achieved. Instead, a plateau in the growth of the optical field is formed. This is a previously unknown operating regime for FELs and is in substantial agreement with the measured performance in the experiment [5]. Furthermore, the modulation of the electron bunch that has been introduced prior to the plateau subsequently gives rise to ballistic bunching which later acts as an optical klystron.

It is well-known that the light slips ahead of the electrons in the undulator at the rate of one wavelength per undulator period. The resonance wavelength $\lambda$, in an FEL is given by

$$\lambda = \lambda_w(1 + K^2/2 + \gamma^2\theta^2)/2\gamma^2, \tag{1}$$

where $\lambda_w$ is the undulator period, $K$ is the undulator strength parameter, $\gamma$ is the relativistic factor and $\theta$ is the observation angle. Hence the slippage time in $N_w$ undulator periods is $\tau_{\text{slip}} = N_w\lambda/c$ in the absence of exponential growth. When there is exponential growth, the group velocity of the optical field is reduced and the slippage is one third that in the absence of exponential growth [12,13].

In the exploration of critical aspects of the fundamental slippage of the light ahead of the electrons within the undulators, we first evaluate the scale of the effects with the simple slippage equation for the ultra-short pulses adjusted as needed in the exponential gain regime. We then describe a detailed comprehensive simulation of the slippage effects on FEL gain and saturated power. These results illuminate the challenges of using ultra-short LPA pulses.

For the LPAFEL under consideration [5], this slippage over the first meter of the undulator is about 75 fs in the absence of exponentiation and 25 fs if there is exponentiation. Since the electron bunch duration is about 27 fs (8 μm length) this implies that the optical field will slip ahead of the electron bunch in the first meter of the undulator and this will have a significant effect on the FEL dynamics.

A preliminary criterion for when slippage is dominant is illustrated in Fig. 1 where the slippage is compared to 130% of the bunch length (i.e., $1.3\sigma_t$) for parameters corresponding to the LPAFEL under consideration [5]. The slippage distance in the exponential regime is given by $l_{\text{slip}} = N_w\lambda/3$. The gain plateau indicated in the figure indeed coincides with the overlap of the slippage and the scaled bunch length value and is consistent with the (unexpected) gain plateau that was reported between about 1.25 m – 1.75 m of the undulator [5]. As discussed below, the application

[†]lumpkin@anl.gov

of slippage for this ultra-short electron bunch can account for the data and explain the plateau.

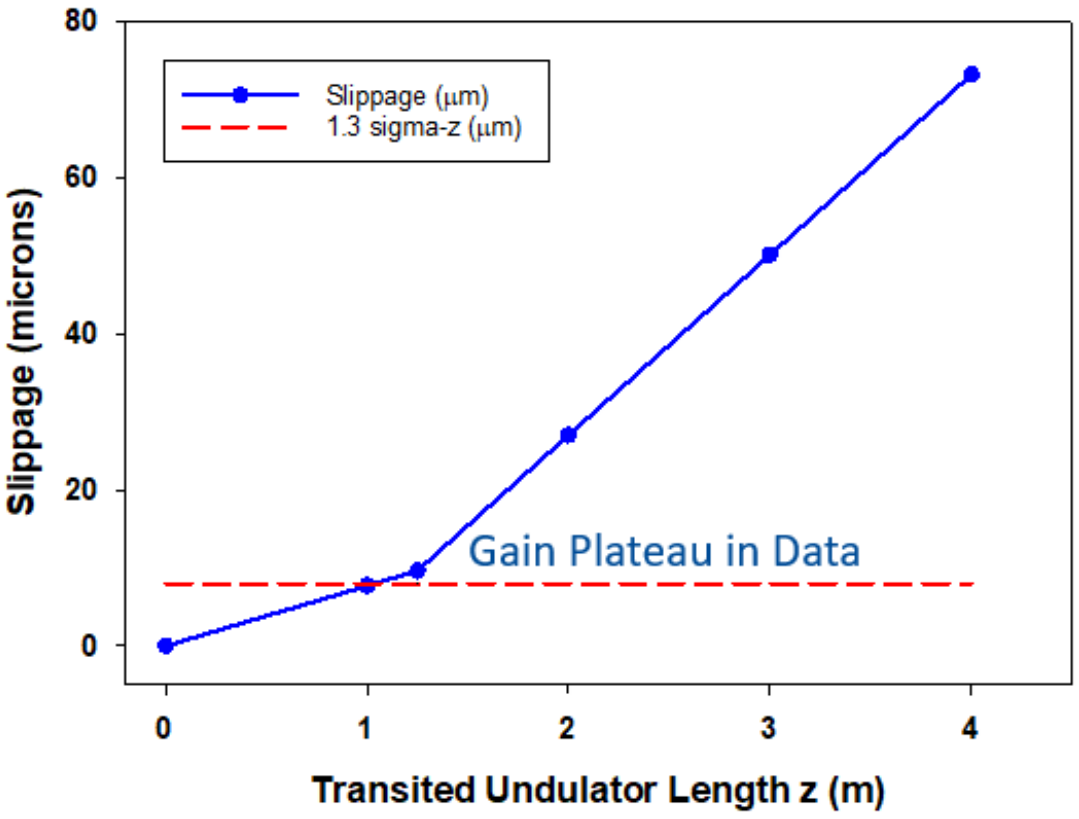

Fig. 1: Comparison of the slippage (blue) and the electron bunch length, (red) for the 420-nm LPAFEL with undulator period 1.8 cm. The unexpected gain plateau reported at 1.25 m [5] is consistent with our slippage hypothesis.

TABLE I: Electron Beam, Undulator and Quadrupole properties.

| **Electron Beam** | |
|---|---|
| Energy | 100 MeV |
| Temporal Profile | Parabolic |
| Bunch Charge | 18 – 36 pC |
| Bunch Duration/Length | 27 fs/8 μm |
| Emittance | 0.25 – 0.65 μm |
| Energy Spread | 0.3 – 0.6% |
| rms Beam Size ($x$ and $y$) | 25 – 36 μm |
| Twiss $\alpha_x$ and $\alpha_y$ | 0.0 |
| **Undulator** | VISA [14] |
| Period | 1.8 cm |
| On-Axis Field Strength | 7.55 kG |
| $K$ | 1.27 |
| Length | 4 m (4 segments) |
| **Quadrupoles** | Integrated [14] |
| Field Gradient | 3.3 kG/cm |
| Quadrupole Length | 3 cm |
| FODO Cell Length | 25 cm |

MINERVA integrates the 6D Lorentz force equations in the presence of the electromagnetic and magnetostatic fields present. What is required is that the position, extent and strength of the magnetostatic fields are specified. At each point in $z$ of the integration, MINERVA will apply the appropriate field information. Note that the algorithm is capable of treating overlapping undulator and quadrupole fields which is the case for the VISA undulator [14] used in the experiment since the quadrupoles are integrated into the undulator design. Once the VISA undulator is defined it is necessary to set up the initial Twiss parameters of the electron beam to describe the transport of the beam through the undulator/FODO lattice. The parameters for the electron beam, undulator and quadrupoles are shown in Table I. Note that these parameters correspond to those used in simulations of the experiment [5,15].

The numerical parameters used in the simulations were as follows. The simulations were conducted with 30 steps per undulator period where slippage is implemented on each step by interpolation and with a beam that consisted of 300 temporal slices each of which contained more than 50,000 macroparticles. Further, the beam is considered to be centered in the time window which was 420 fs in duration. We note that the SVEA is valid as long as the bunch length is longer than the cooperation length [16] which is approximately 1.9 μm for the experimental parameters.

TABLE II: Estimates of the Data Points from Ref. [5].

| z (m) | Data (J) | Lower Std Dev (J) | Upper Std Dev (J) |
|---|---|---|---|
| 0.25 | $3.5 \times 10^{-11}$ | $1.0 \times 10^{-11}$ | $1.5 \times 10^{-11}$ |
| 0.75 | $1.4 \times 10^{-9}$ | $1.1 \times 10^{-9}$ | $5.1 \times 10^{-9}$ |
| 1.25 | $6.0 \times 10^{-9}$ | $4.5 \times 10^{-9}$ | $3.4 \times 10^{-8}$ |

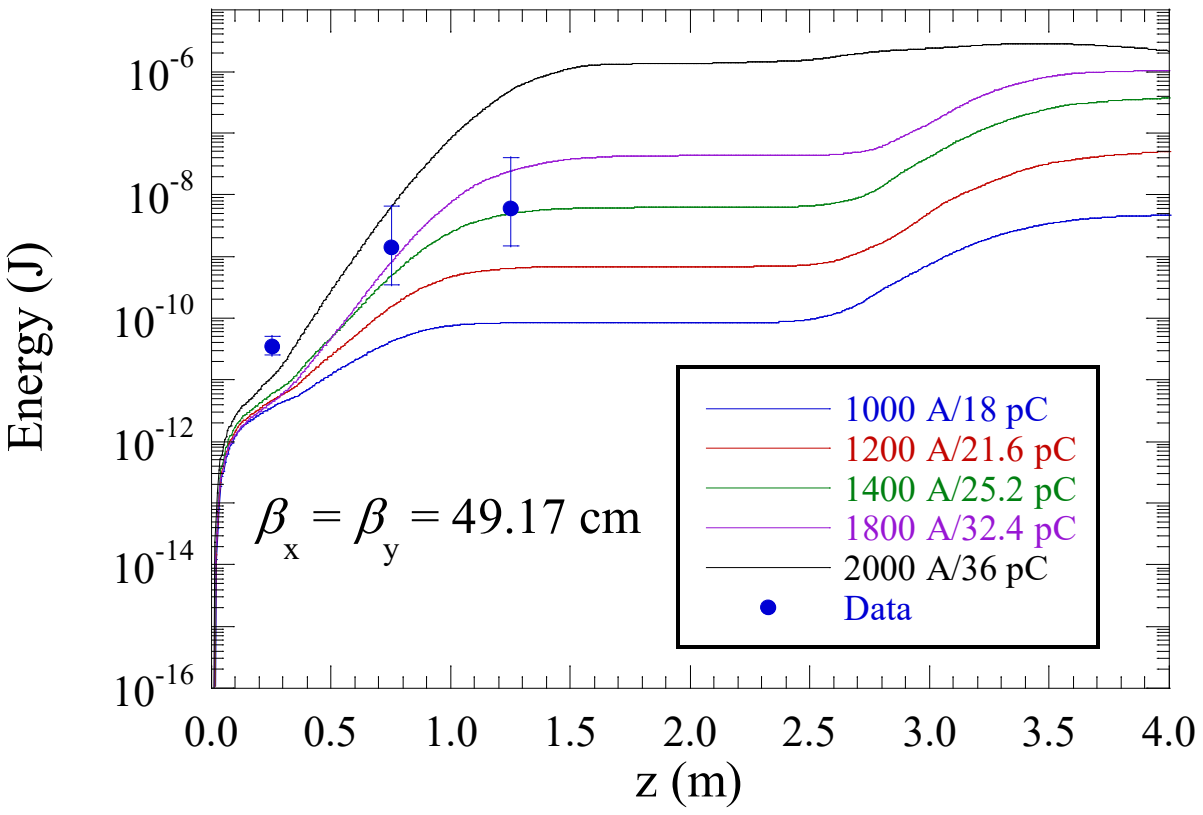

Fig. 2: Simulated pulse energies vs $z$ for $\beta_x = \beta_y = 49.17$ cm. The data were extracted from the experiment [5].

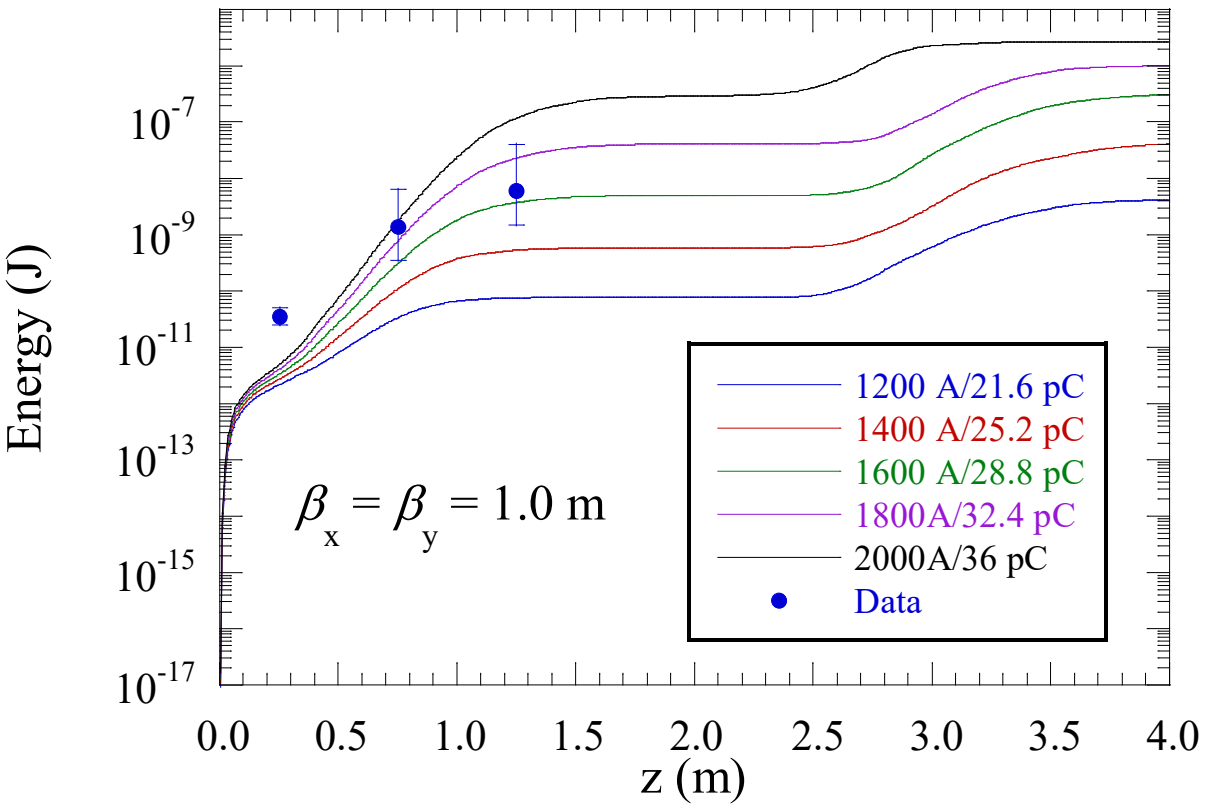

Fig. 3: Simulated pulse energies vs $z$ for $\beta_x = \beta_y = 1.0$ m. The data were extracted from the experiment [5].

The experimental measurements of the pulse energy at three points in the first 1.25 m of the undulator [5] are shown in Table II (the extraction of the data points from the paper was accomplished using ChatGPT). Simulations with MINERVA are shown in Figs. 2 and 3 for energy spreads of 0.004, an emittance of 0.25 μm and $\beta_x$ and $\beta_y$ of 49.17 cm (beam size of 25 μm) and 1.0 m (beam size of 36 μm) respectively. We note that the smaller beam size is associated with a higher current density and, therefore, a higher growth rate for a given current/bunch charge. These are in the range quoted in the article [5]. One can see in the figures that there is exponential growth over approximately 0.4 – 0.8 m of the undulator which then rolls over and forms a plateau prior to 1.25 m. This is in agreement with the observation that a plateau forms prior to 1.75 m along the undulator [5]. As a result, there is no need to invoke the possible transverse misalignment of the undulator after the first meter to account for the plateau formation [5]. Energies in the range of up to about 5 nJ in agreement with the experiment are found for currents/bunch charges of about 1400 A/25.2 pC for the case shown in Fig. 2 and for about 1600 A/28.8 pC for the case shown in Fig. 3. As a result, slippage proceeds at the rate of 75 fs/m outside of this exponential regime and that, therefore, slippage over the 1.25 m distance over which data has been taken would be larger than the 27-fs bunch duration. This is consistent with the experimental measurements. The gain length over the range 0.4 – 0.8 m is approximately 10 cm which is close to the theoretical prediction of about 7 cm [16]. This is shorter than quoted in ref. 5 (18 cm) where the gain length is found by fitting the three data points to exponential growth and the lower value is due to the inclusion of the third data point which is beyond the exponential gain region.

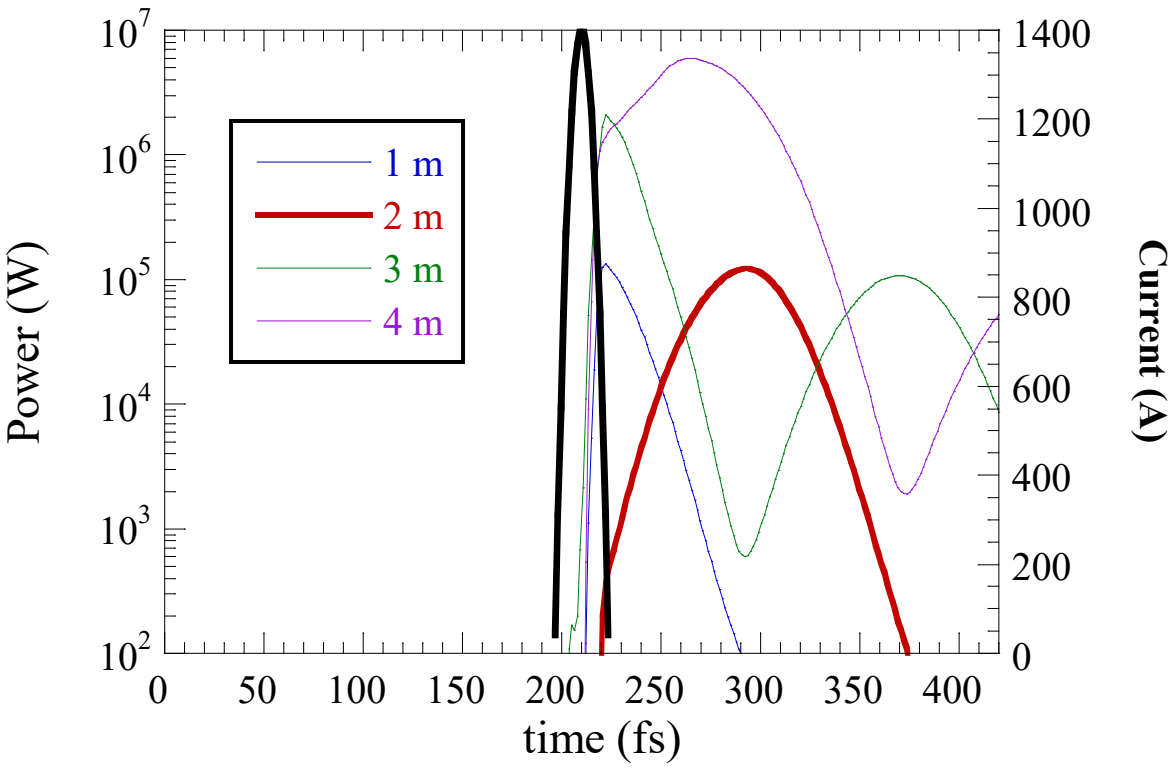

Fig. 4: Plot of the simulation time window showing the optical field profiles at four $z$ positions being increasingly ahead of the electron beam pulses. The current profile is shown in black (right axis).

What is most interesting is that after some latency period there is additional growth. What is happening is that while the optical pulse slips ahead of the electron bunch over the first meter or so of the undulator, it leaves behind a modulated electron bunch which is preconditioned for further radiation in the undulator. Hence, this is acting like an optical klystron (OK) where the first meter of the undulator acts like the modulator while the later sections of the undulator act like the radiator. In the absence of a chicane which is typically used to enhance the bunching in optical klystrons, the additional bunching here is ballistic bunching which is what is found in the typical klystron amplifier tubes.

Note that this mechanism might not be relevant for a GeV beam at x-ray wavelengths because slippage is much less important unless the bunches are extremely short.

The evolution of the optical pulse vs $z$ for the case shown in Fig. 2 is shown in Fig. 4, where the time window is 420 fs in duration and the current profile is given by the right axis in black at the center of the time window. The optical field profile is shown at 1 m (blue), 2 m (red), 3 m (green), and 4 m (magenta) along the undulator. Note that the electron beam is always centered in the time window.

Observe that:

1. The blue line represents the optical field after 1 meter of the undulator and peaks at the edge of the electron bunch; hence, the bulk of the optical field has largely advanced beyond the electrons.
2. The red line shows the optical field after 2 m and there is no overlap between the optical field and the electron bunch. It has advanced about an additional 75 fs beyond the position of the pulse after 1 m of the undulator in the non-exponential growth regime.
3. The green line shows the optical field after 3 m of the undulator and has two distinct components. One component has advanced a further 75 fs or so beyond the pulse after 2 m (red line). A second, larger component has been generated within the electron bunch and has already advanced out of the electron bunch. This is the component that has been generated by the modulation of the electrons and corresponds to the growth in the pulse energy shown in the energy vs $z$ plot.
4. Finally, there is a broadening of the optical profile after 4 m of undulator as shown in the magenta line. This might be termed the OK component of the emission.

In summary, we have identified slippage effects in SASE FELs for ultrashort LPA pulses with an approximate calculation and then with the detailed time-dependent MINERVA simulations. The simulations required extremely fine scale implementations of slippage (see Fig. 5 below). Good agreement was found in simulation with the observed data points [5] and the observed plateau was reproduced. The cause was identified as the rapid slippage of the optical pulse ahead of the electron bunch. This effect is previously unobserved in FELs, but it can be a challenge for LPAFELs with ultra-short pulses at these wavelengths as shown in the simulations. In addition, the existence of the optical klystron effect was unexpected, and this may have important implications for future LPAFEL experiments.

*Acknowledgments* – This work was supported (HPF) by the United States Department of Energy under contract DE-SC0024397.

*Data availability* – The data that support the findings of this article are not publicly available upon publication because it is not technically feasible and/or the cost of preparing, depositing, and hosting the data would be prohibitive within the terms of this research project. The data are available from the authors upon reasonable request. MINERVA is available as an open-source download hosted at: https://gitlab.utwente.nl/tnw/ap/lpno/public-projects/MINERVA/-/releases

# End Matter

The majority of FEL simulation codes in use today employ the slowly-varying envelope approximation (SVEA) in which the wave equation is averaged over the wave period. This greatly reduces the number of integration steps in $z$ thereby speeding up the integration. It is well-known that the SVEA approximation is valid as long as the bunch length is longer than the cooperation length [17], which is the case for the experiment under consideration [5]. However, there are two broad classes of SVEA codes in use. In one class (including, among others, GENESIS [15], FAST [18], GINGER [19] and SIMPLEX [20]), the so-called wiggler-averaged orbit approximation (WAO) is made where the particle orbit equations are averaged over an undulator period and only two equations are integrated per particle for the energy and phase. Transverse motion is included analytically. This means that the integration step is in multiples of an undulator period and slippage can be implemented in the SVEA/WAO codes only at intervals of an undulator period or longer. In the other class (including MINERVA), the complete Lorentz force equations are integrated per particle and the integration step must be short enough to resolve the wiggle-motion in the undulators. As a result, slippage can be implemented at intervals shorter than an undulator period.

The reported GENESIS simulations [5] did not show the plateau of the gain after 1.25 m, but showed continued gain out to 4 m. In contrast, the MINERVA simulations reported in this paper, which are in good agreement with the experiment, used 30 integration steps per undulator period and slippage was implemented on each step by interpolation. This implies that the rapid slippage in this experiment necessitates a simulation procedure that implements slippage more often than once per undulator period.

In order to demonstrate this, MINERVA was run with applications of slippage at varying intervals for the case shown in Fig. 2 for 1400 A/25.2 pC. The results of simulations with 30 integration steps per undulator period, (i.e. $\Delta z = \lambda_w/30$) are shown in Fig. 5 for four choices of the interval between applications of slippage: after each step, after 10 steps, after 20 steps and after 30 steps. Note that taking 30 integration steps per undulator period and applying slippage after 30 steps means that slippage will only be implemented once per undulator period (as in the case of the SVEA/WAO simulations such as in GENESIS). Observe that there is a relatively uniform transition from the case of when slippage is applied on every integration step (blue line), which is in good agreement with the experiment, as the interval increases to once every 10 steps then once every 20 steps and ultimately to once every 30 steps. This last case, which implements slippage once per undulator period as in the simulations in the paper, shows continued growth after 1-m of undulator just as in the GENESIS simulations [5]. As the intervals between slippage implementations increase over this range, the exponential region increases in length. The plateau forms progressively later and at higher energies until at slippage implementations every 30 steps (once per undulator period) there is no perceptible plateau, and the interaction proceeds to saturation. This supports our contention that when the optical field slips ahead of the electron bunch as rapidly as in this LPAFEL simulations must apply slippage more often than once per undulator period.

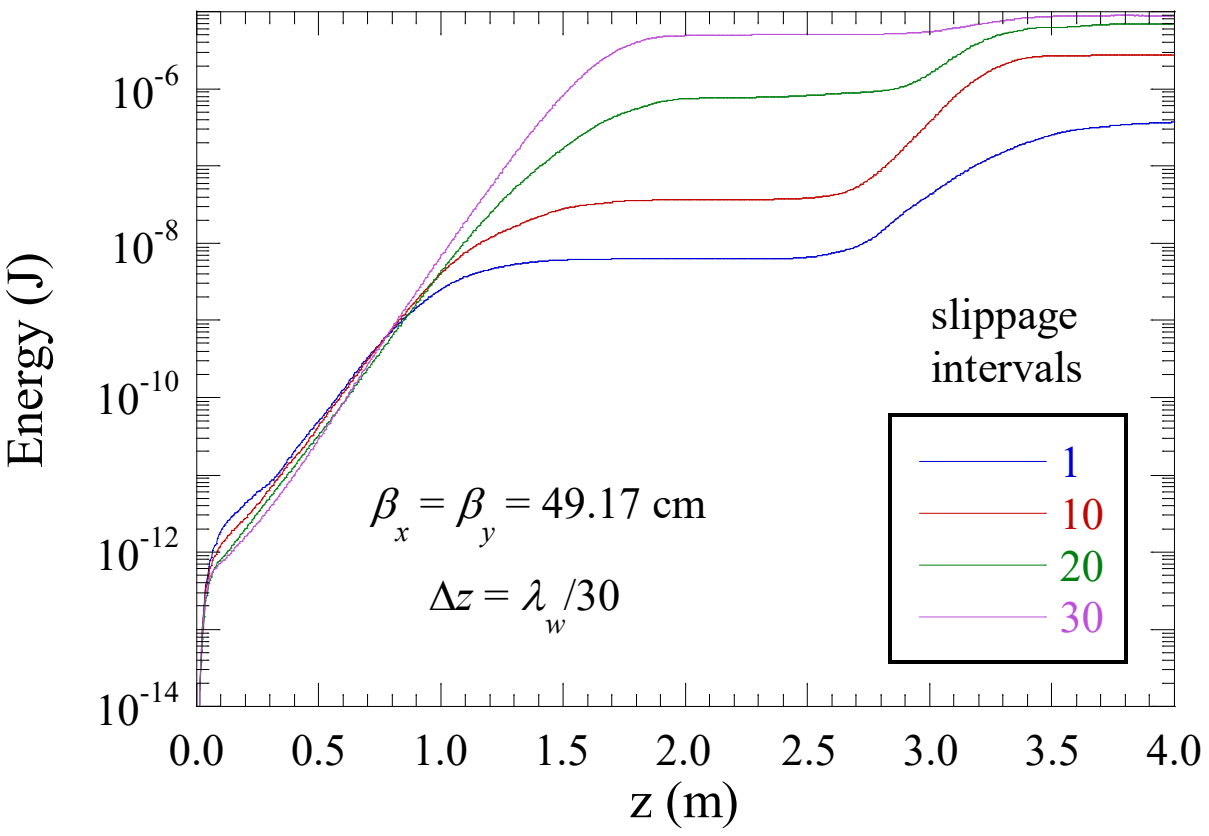

Fig. 5: Comparison of MINERVA simulations for 30 integration steps per undulator period and implementation of slippage after intervals of 1, 10, 20 and 30 steps through the undulator.

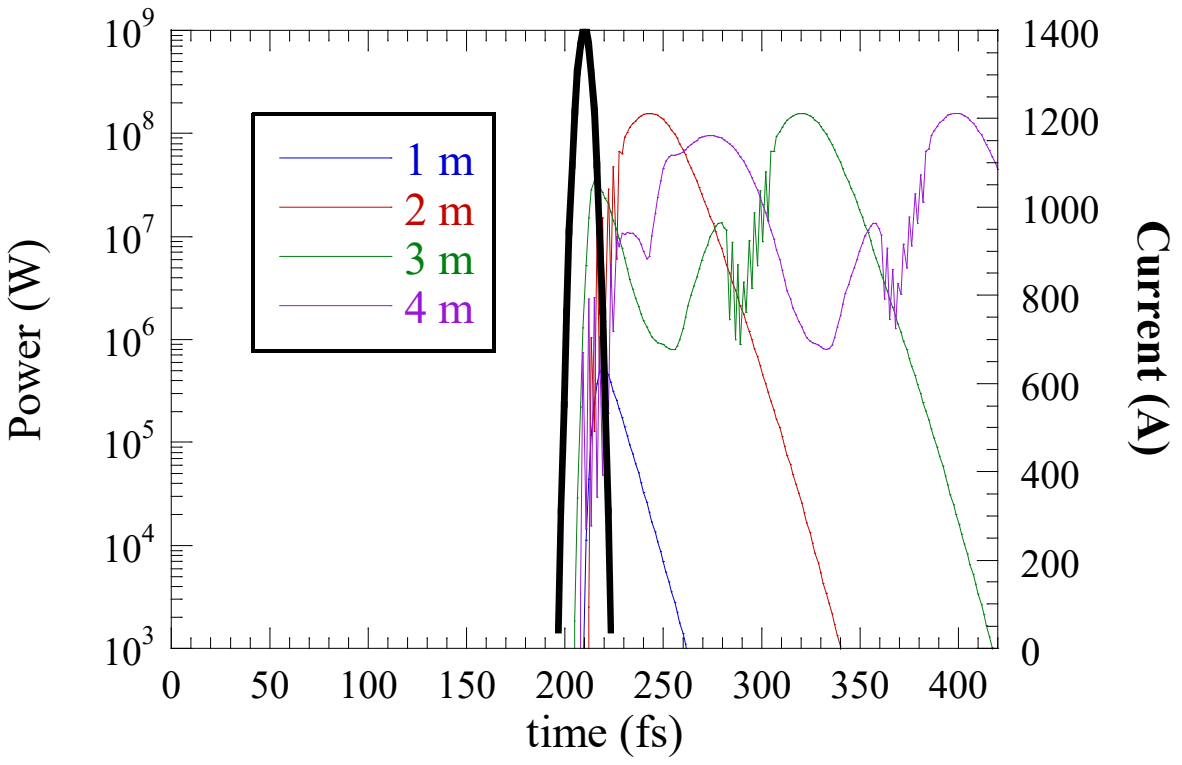

Fig. 6: Plot of the simulation time window showing the optical field profiles at four $z$ positions when slippage is implemented once per undulator period.

Plots of the powers vs time when slippage is applied once per undulator period is shown in Fig. 6. This plot corresponds to what is shown in Fig. 4 except that slippage has been applied in that figure 30 times per undulator period while slippage has been implemented only once per undulator period in Fig. 6. Figure 6 corresponds to the simulation shown in Fig.5 (magenta line with slippage implemented once per undulator period) and reflects the continued growth of the optical field by more than three orders of magnitude. There are three main observations to be drawn from the figure as follows:

1. There are three main peaks associated with 2 m (red), 3 m (green) and 4 m (magenta) at the following times in the pulse: 245 fs (red), 320 fs (green) and 395 fs (magenta). Note that these three points are separated by 75 fs which is the amount of slippage we expect over 1 m without exponential growth.
2. The three points described above show about the same powers. This is expected since the pulse energy is relatively constant after 2 m of undulator. Note that there is some additional growth near the end of the undulator which may correspond to the optical klystron effect, but it is small.
3. There are small peaks in each of these curves trailing the main peaks which are interpreted as the optical klystron effect, but they are small.

The figure, therefore, shows graphically the effect of a too coarse implementation of slippage for the ultra-short electron bunches in this LPAFEL experiment.

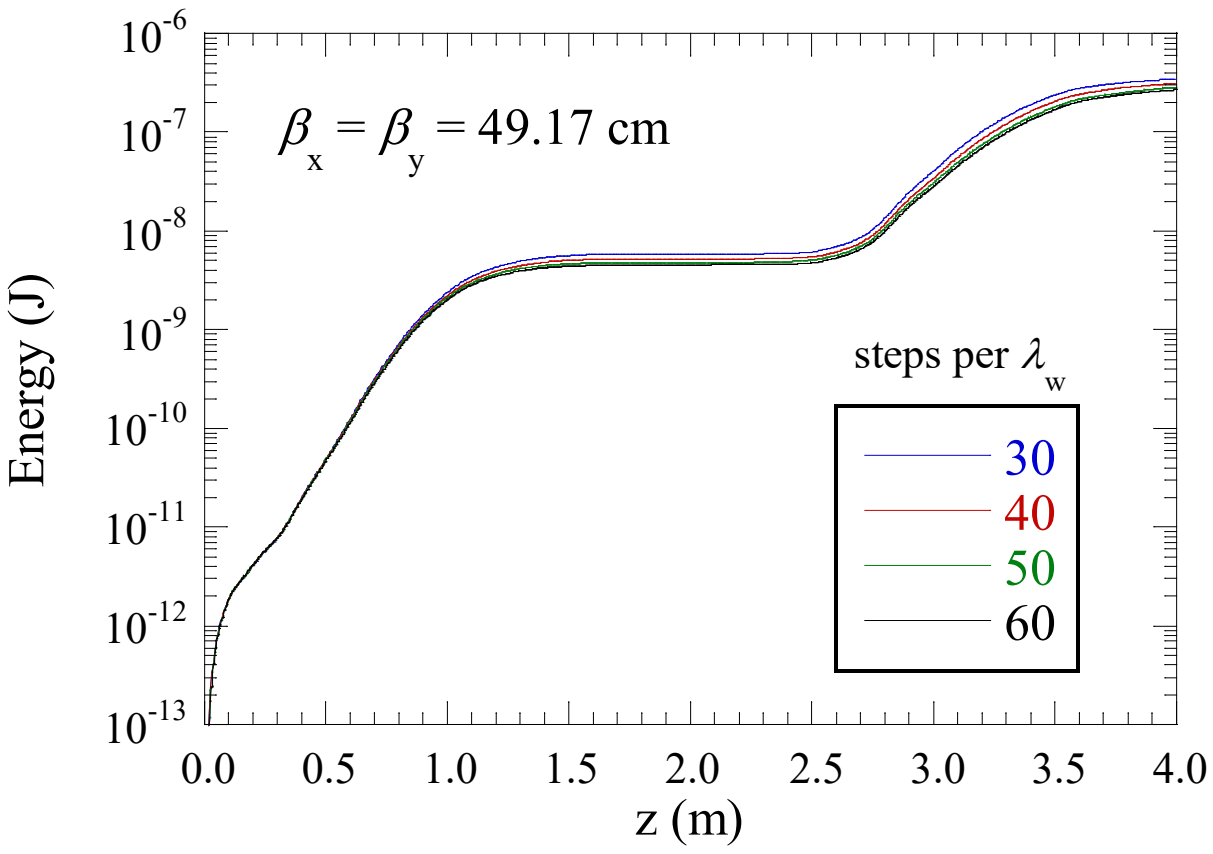

Fig. 7: Comparison of MINERVA simulations with spatial steps (30, 40 50, 60) per undulator period showing convergence using 30 steps per undulator period.

In order to demonstrate that numerical convergence has been achieved using 30 integration steps per undulator period and implementation of slippage on each step, we consider simulations with shorter spatial steps of 40, 50 and 60 per undulator period with slippage implementation on each step in each case. The results are shown in Fig. 7 where we plot the energy vs distance along the undulator and which shows negligible differences between the various cases.

We conclude that for this experiment with extremely large slippage, simulations using 30 integration steps per undulator period with slippage implemented on each step are required and has achieved convergence. Furthermore, simulation codes based upon the SVEA/WAO formulations are unable to capture the relevant physics because slippage cannot be implemented on such short intervals.